\documentclass[conf]{new-aiaa} 
\usepackage[utf8]{inputenc}

\usepackage{graphicx}
\usepackage{svg}

\usepackage{amsmath}
\usepackage{dsfont}
\usepackage{hhline}
\usepackage{booktabs}
\usepackage{tabularx}
\usepackage{multirow}
\usepackage{boldline}
\usepackage{bm}
\usepackage{makecell}
\usepackage{indentfirst}
\usepackage{diagbox}

\usepackage{amsmath} 
\usepackage{amsfonts}
\usepackage{amsthm}

\usepackage{float} 

\usepackage{subcaption}

\usepackage{tikz}
\usetikzlibrary{circuits.ee.IEC}
\usetikzlibrary{shapes,arrows,calc,positioning}
\tikzstyle{bigblock} = [draw, fill=blue!20, rectangle, 
    minimum height=6em, minimum width=8em]
\tikzstyle{medblock} = [draw, fill=blue!20, rectangle, 
    minimum height=4em, minimum width=4em]    
\tikzstyle{mux} = [draw, fill=black!20, rectangle, 
    minimum height=5em, minimum width=0.1em]    
\tikzstyle{smallblock} = [draw, fill=blue!20, rectangle, 
    minimum height=2em, minimum width=3em]
    
\tikzstyle{data_block} = [draw, fill=green!20, rectangle, 
    minimum height=2em, minimum width=3em]
\tikzstyle{ops_block} = [draw, fill=blue!20, rectangle, 
    minimum height=2em, minimum width=3em]    
\tikzstyle{est_block} = [draw, fill=red!20, rectangle, 
    minimum height=2em, minimum width=3em]    
    
\tikzstyle{sum} = [draw, fill=blue!20, circle, node distance=1cm,minimum height=0.5cm]
\tikzstyle{signal} = [coordinate]
\tikzstyle{pinstyle} = [pin edge={to-,thin,black}]
\tikzstyle{block} = [draw, fill=blue!20, rectangle, 
    minimum height=3em, minimum width=9em]
\tikzstyle{blockS} = [draw, fill=blue!20, rectangle, 
    minimum height=3em, minimum width=4em]    
\tikzstyle{input} = [coordinate]
\tikzstyle{output} = [coordinate]

\tikzstyle{gain} = [draw, fill=blue!20, regular polygon, regular polygon sides=3, shape border rotate=30]
\tikzstyle{gain_vert} = [draw, fill=blue!20, regular polygon, regular polygon sides=3, shape border rotate=0]

\usetikzlibrary{matrix}

\usetikzlibrary{positioning}
\usetikzlibrary{math} 

\usetikzlibrary{decorations.pathmorphing}

\usepackage{hyperref}
\usepackage{xcolor}
\hypersetup{
    colorlinks,
    linkcolor={blue!100!black},
    citecolor={blue!50!black},
    urlcolor={blue!80!black}
}

\newcommand{\bc}{\begin{center}}
\newcommand{\ec}{\end{center}}
\newcommand{\benum}{\begin{enumerate}}
\newcommand{\eenum}{\end{enumerate}}

\newcommand{\matl}{\left[ \begin{array}}
\newcommand{\matr}{\end{array} \right]}

\renewcommand{\matl}{\begin{bmatrix}}
\renewcommand{\matr}{\end{bmatrix}}

\newcommand{\matls}{\left[ \begin{smallmatrix}}
\newcommand{\matrs}{\end{smallmatrix} \right]}
\newcommand{\isdef}{\stackrel{\triangle}{=}}

\newcommand{\rmC}{{\rm C}}

\newcommand{\rmS}{{\rm S}}
\newcommand{\rmT}{{\rm T}}

\newcommand{\BBR}{{\mathbb R}}

\newcommand{\SB}{{\mathcal B}}
\newcommand{\SC}{{\mathcal C}}

\newcommand{\SK}{{\mathcal K}}

\newcommand{\SM}{{\mathcal M}}

\usepackage{enumitem,amssymb}
\newlist{todolist}{itemize}{2}
\setlist[todolist]{label=$\square$}
\usepackage{pifont}

\usepackage[colorinlistoftodos,textwidth=1 in,textsize=footnotesize]{todonotes}

\title{Vibration Suppression in Soft-Supported Helicopter Airframe via Dynamic Mode Adaptive Control}

\title{Adaptive Vibration Suppression in a \\ Soft-Supported Beam Model of Helicopter Airframe Dynamics}

\author{
Christian Henry Paje\footnote{Undergraduate Student, Department of Mechanical Engineering, University of Maryland, Baltimore County. \texttt{cpaje2@umbc.edu}},
Juan Augusto Paredes Salazar\footnote{Postdoctoral Research Fellow, Department of Mechanical Engineering, University of Maryland, Baltimore County. \texttt{japarede@umbc.edu}},
and
Ankit Goel\footnote{Assistant Professor, Department of Mechanical Engineering, University of Maryland, Baltimore County. \texttt{ankgoel@umbc.edu}}
}

\affil{University of Maryland, Baltimore County, Baltimore, MD 21250}

\begin{document}
\maketitle


\begin{abstract}
Helicopter airframes are subjected to periodic rotor-induced loads that excite structural vibrations and can degrade performance, structural integrity, and passenger comfort.
Suppressing these vibrations is challenging because structural dynamics can be complex and uncertain, limiting the effectiveness of controllers that rely on accurate mathematical models.
Motivated by these challenges, this paper develops a soft-supported beam surrogate model for investigating adaptive vibration suppression in helicopter-like flexible structures.
A lumped-parameter model is developed to capture the flexible structural dynamics of the beam, with localized spring--damper elements providing compliant boundary conditions.
%
%
Dynamic Mode Adaptive Control (DMAC) is investigated to suppress harmonic vibrations by combining online system identification with feedback controller synthesis using measured displacement and velocity data, without requiring knowledge of the beam dynamics for controller synthesis.
Numerical simulations demonstrate vibration attenuation under harmonic excitation, including cases in which the disturbance frequency differs from the frequency incorporated in the controller's internal model.
Monte Carlo simulations further investigate the sensitivity of closed-loop performance to variations in structural parameters and damping coefficients.
These results demonstrate the potential of DMAC for adaptive vibration suppression in flexible structures with uncertain dynamics.
\end{abstract}

\section{Introduction}
\label{sec:intro}
Helicopter airframe vibrations remain a major challenge in both conventional and compound rotorcraft due to the strong periodic loads generated by the rotor system \cite{saetti2024effects,kessler2011active}.
These vibrations can degrade structural integrity, reduce component life, increase maintenance costs, and negatively affect passenger comfort \cite{tamer2019evaluation}.
The problem is particularly severe in lift-offset compound helicopters, where high-speed flight and rigid coaxial rotor configurations generate significant multi-per-revolution vibratory loads on the airframe \cite{park2019vibration}.

Several studies have investigated active vibration control systems (AVCS) for reducing helicopter airframe vibrations using experimentally validated structural models.
In particular, the work in \cite{bang2023active} developed a detailed one-dimensional stick model of the Sikorsky X2 Technology Demonstrator (X2TD) airframe and demonstrated substantial vibration attenuation using force generators, accelerometers, and a filtered-x least mean square (Fx-LMS) control algorithm.
The study further showed that small-scale dynamically similar structures can effectively reproduce the dominant vibration characteristics of the full-scale helicopter airframe.
More recently, \cite{song2025adaptive} investigated adaptive feedforward vibration suppression using piezoelectric stack actuators and an experimentally validated scaled helicopter cabin-floor model.

The performance of active vibration control systems can be sensitive to modeling errors and uncertainties in structural dynamics.
For example, \cite{kai2021active} demonstrated that large dynamic modeling errors can degrade helicopter fuselage vibration suppression and proposed an online frequency-response identification approach to improve control performance.
These challenges motivate the investigation of adaptive control methods that can suppress structural vibrations without relying on accurate models of the underlying dynamics.
Simplified flexible-structure models provide a useful setting for such investigations by retaining important vibration characteristics while allowing systematic evaluation of controller performance under uncertainty.

Motivated by these challenges, this paper develops a soft-supported beam model as a simplified surrogate for investigating adaptive vibration suppression in helicopter-like flexible structures.
The beam is represented using a lumped-parameter formulation with localized spring--damper supports that introduce compliant boundary conditions.
The stiffness and location of elastic supports can significantly influence the natural frequencies and mode shapes of flexible beams \cite{roncevic2019closed}.
The resulting model provides a computationally tractable setting for evaluating adaptive vibration suppression under uncertain structural dynamics.

To suppress harmonic structural vibrations, this work investigates the use of Dynamic Mode Adaptive Control (DMAC), a data-driven adaptive control framework that combines online local system identification with LQR feedback synthesis \cite{oveissi2026dmac}.
Unlike approaches that rely on a fixed structural model for controller synthesis, DMAC estimates local system dynamics from measured data and updates the feedback controller online.
For harmonic disturbance rejection, the controller incorporates an internal model of a prescribed disturbance frequency without requiring prior knowledge of the beam dynamics.
The approach is evaluated using numerical simulations, including cases in which the disturbance frequency differs from the frequency incorporated in the internal model.

The main contribution of this work is twofold.
First, a soft-supported beam surrogate model is developed to provide a simplified representation of flexible structural dynamics for investigating vibration suppression.
Second, the paper evaluates the application of DMAC to harmonic vibration suppression in this model, including its performance under disturbance-frequency mismatch and its sensitivity to variations in structural parameters through Monte Carlo simulations.

The remainder of the paper is organized as follows.
Section~\ref{sec:model} presents the soft-supported beam model and its lumped-parameter representation.
Section~\ref{sec:control} presents the DMAC framework for adaptive vibration suppression.
Section~\ref{sec:simulations} presents numerical simulations demonstrating disturbance attenuation and sensitivity to structural parameter variations.
Section~\ref{sec:limitations} discusses the limitations of the present study and directions for future work.
Finally, Section~\ref{sec:conclusions} provides concluding remarks.

\section{Soft-Supported Beam Model}
\label{sec:model}
This work considers a flexible beam with compliant supports as a surrogate model for helicopter airframe vibration dynamics, as illustrated in Figure \ref{fig:soft_supported_beam_models}(a).
Let $w(x,t)$ denote the transverse displacement of a uniform Euler--Bernoulli beam on the interval $x\in[0,L]$.
The beam is supported by two compliant mounts located at $x=\ell_1$ and $x=\ell_2$, where
$0 \leq \ell_1 < \ell_2 \leq L.$
Each support is modeled as a linear translational spring--damper pair acting in the transverse direction.
The beam dynamics are governed by
\begin{equation}
\rho A w_{tt}(x,t)
+
c_d w_t(x,t)
+
EI w_{xxxx}(x,t)
=
\SB_d(x)d(t)
+
\sum_{j=1}^{m} b_j(x)u_j(t)
-
\sum_{r=1}^{2}
\delta(x-\ell_r)
\left(
k_r w(\ell_r,t)
+
c_r w_t(\ell_r,t)
\right),
\label{eq:beam_pde_soft}
\end{equation}
where $\rho$ is the density, $A$ is the cross-sectional area, $EI$ is the bending stiffness, $c_d$ is a distributed damping coefficient, $d(t)$ is an external disturbance, and $u_j(t)$ are actuator inputs.
The constants $k_r$ and $c_r$ denote the stiffness and damping of the compliant support located at $x=\ell_r$.
The Dirac delta terms model the localized restoring forces applied by the compliant supports.

Since the compliant supports act at internal points along the beam span, the beam ends are modeled as free boundaries.
Thus,
\begin{align}
w_{xx}(0,t) &= 0,
\quad 
w_{xxx}(0,t) = 0,
\quad
w_{xx}(L,t) = 0,
\quad
w_{xxx}(L,t) = 0.
\label{eq:free_free_bc}
\end{align}
These conditions correspond to zero bending moment and zero shear force at the beam ends.

\subsection{Symmetric Support}
For a symmetrically soft-supported beam, the support locations and parameters satisfy
$\ell_2 = L-\ell_1,
k_1 = k_2 = k_s,
$ and $
c_1 = c_2 = c_s.$
The resulting continuum configuration is illustrated in Figure \ref{fig:soft_supported_beam_models}(a).
The support compliance modifies the effective modal characteristics of the structure, including the natural frequencies, damping ratios, and mode shapes.
This behavior is representative of helicopter airframes, where structural flexibility and mounting compliance strongly influence the vibration response under rotor-induced excitation.

\begin{figure}[h]
    \centering
    \begin{tikzpicture}[
        scale=0.95,
        every node/.style={font=\small},
        mass/.style={circle, draw, fill=gray!15, minimum size=7mm},
        spring/.style={
        decorate,
        decoration={
            coil,
            aspect=0.45,
            segment length=1mm,
            amplitude=1mm
        }
    },
        damper/.style={thick},
        force/.style={->, thick},
        support/.style={thick}
    ]

    \node[font=\bfseries] at (5,-2.1) {(a) Continuum beam model};

    \draw[ultra thick] (0,0) -- (10,0);

    \draw[->] (0,-1.25) -- (10.5,-1.25) node[right] {$x$};
    \node at (0,-1.55) {$0$};
    \node at (10,-1.55) {$L$};

    \draw[dashed] (3,0) -- (3,-1.25);
    \draw[dashed] (7,0) -- (7,-1.25);
    \node at (3,-1.55) {$\ell_1$};
    \node at (7,-1.55) {$\ell_2$};

    \draw[spring] (3,-0.05) -- (3,-1.25);
    \draw[spring] (7,-0.05) -- (7,-1.25);
    \draw[thick, support] (2.75,-1.25) -- (3.25,-1.25);
    \draw[thick, support] (6.75,-1.25) -- (7.25,-1.25);
    \node[right] at (3.15,-0.55) {$k_1,c_1$};
    \node[left, xshift=-0.5em] at (7.15,-0.55) {$k_2,c_2$};

    \draw[force, red] (1.8,1.0) -- (1.8,0.12);
    \node[above, red] at (1.8,1.0) {$d(t)$};

    \draw[force, blue] (8.2,0.12) -- (8.2,1.0);
    \node[above, blue] at (8.2,1.0) {$u(t)$};

    \draw[->] (-0.45,-0.4) -- (-0.45,0.9) node[above] {$w(x,t)$};

    \node[align=left] at (1.15,-0.75) {$w_{xx}(0,t)=0$\\$w_{xxx}(0,t)=0$};
    \node[align=left] at (8.85,-0.75) {$w_{xx}(L,t)=0$\\$w_{xxx}(L,t)=0$};

    \begin{scope}[yshift=-4.0cm]
    \node[font=\bfseries] at (5,-2.1) {(b) Lumped-parameter model};

    \draw[->] (0,-1.25) -- (10.5,-1.25) node[right] {$x$};
    \node at (0,-1.45) {$0$};
    \node at (10,-1.45) {$L$};

    \draw[dotted, thick] (7.75,0) -- (9.9,0);
    \foreach \x/\lab in {0.7/1,2.0/2,3.3/3,6.0/i,7.3/{i+1},8.5/{i_u},9.9/{n_b}} {
        \node[mass] (n\lab) at (\x,0) {$\lab$};
    }

    \draw[spring] (1.05,0) -- (1.65,0);
    \draw[spring] (2.35,0) -- (2.95,0);
    \draw[dotted, thick] (3.75,0) -- (5.55,0);
    \draw[spring] (6.35,0) -- (6.95,0);

    \draw[spring] (3.3,-0.35) -- (3.3,-1.25);
    \draw[spring] (7.3,-0.48) -- (7.3,-1.25);
    \draw[thick, support] (3.05,-1.25) -- (3.55,-1.25);
    \draw[thick, support] (7.05,-1.25) -- (7.55,-1.25);
    \node[right] at (3.35,-0.65) {$k_1,c_1$};
    \node[right] at (6.25,-0.65) {$k_2,c_2$};

    \draw[force, red] (2.0,1.0) -- (2.0,0.4);
    \node[above, red] at (2.0,1.0) {$d_j(t)$};

    \draw[force, blue] (8.5,0.4) -- (8.5,1.0);
    \node[above, blue] at (8.5,1.0) {$u_j(t)$};

    \node[above] at (0.7,0.45) {$w_1$};
    \node[above] at (6.0,0.45) {$w_i$};
    \node[above] at (9.9,0.45) {$w_{n_b}$};


    \end{scope}

    \end{tikzpicture}
    \caption{Continuum and lumped-parameter representations of the soft-supported beam.}
    \label{fig:soft_supported_beam_models}
\end{figure}

\subsection{Lumped-Parameter Model}
To obtain a finite-dimensional model for simulation and control design, the continuum model in \eqref{eq:beam_pde_soft} is approximated by the lumped-parameter representation shown in Figure \ref{fig:soft_supported_beam_models}(b).
The beam is divided into $n_b$ elements of equal length
$\Delta L \isdef \frac{L}{n_b}.$
Let $p_i$ denote the endpoint of the $i$th element farthest from the left end, and let $w_i(t)$ denote the transverse displacement of $p_i$.

The LP model is obtained by approximating the distributed beam deformation using the nodal displacements $w_i(t)$.
The local beam slope over each element is approximated by a finite difference, and the change in slope between adjacent elements provides a discrete approximation of beam curvature.
Thus, the bending energy in the Euler--Bernoulli model is represented by torsional elastic energy associated with relative rotations between neighboring elements.
The compliant supports are included as localized spring--damper forces applied to the nodes nearest $x=\ell_1$ and $x=\ell_2$.

Using this discretization, the kinetic energy is constructed from the translational and rotational kinetic energies of the beam elements, while the potential energy is constructed from the internal bending energy and the support spring energy.
Applying Lagrange's equations yields
\begin{equation}
\SM\ddot w
+
\SC\dot w
+
\SK w
=
\SB_u u
+
\SB_d d,
\label{eq:lpm_second_order}
\end{equation}
where
$w(t)
\isdef
\begin{bmatrix}
w_1(t) & \cdots & w_{n_b}(t)
\end{bmatrix}^{\rmT}, $
$\SM$ is the lumped mass matrix, $\SC$ is the damping matrix, $\SK$ is the stiffness matrix, $\SB_u$ maps actuator forces into the beam coordinates, and $\SB_d$ maps the disturbance force into the beam coordinates.
The stiffness matrix can be decomposed as
\begin{equation}
\SK = \SK_b + \SK_s,
\end{equation}
where $\SK_b$ is the bending stiffness contribution and $\SK_s$ is the localized support stiffness contribution.
The damping matrix includes structural damping and localized support damping.
In the lumped-parameter model, structural damping is represented using Rayleigh damping, that is,
\begin{equation}
    \SC_R = \alpha \SM + \beta \SK_b,
\end{equation}
where $\alpha$ and $\beta$ are the Rayleigh damping coefficients.
The total damping matrix is obtained by adding the localized support damping contributions to $\SC_R$.

\subsection{Input and Disturbance Topology}
Let 
$i_{u_1},\dots,i_{u_m}\in\{1,\dots,n_b\}$ denote the actuator locations and 
$i_{d_1},\dots,i_{d_{n_d}}\in\{1,\dots,n_b\}$ denote the disturbance locations.
Let
$u(t)\in\mathbb{R}^{m}
$ and $
d(t)\in\mathbb{R}^{n_d}.$
Then,
\begin{equation}
\SB_u =
\begin{bmatrix}
e_{n_b,i_{u_1}} & \cdots & e_{n_b,i_{u_m}}
\end{bmatrix},
\qquad
\SB_d =
\begin{bmatrix}
e_{n_b,i_{d_1}} & \cdots & e_{n_b,i_{d_{n_d}}}
\end{bmatrix},
\end{equation}
where $e_{n_b,i}$ is the $i$th canonical basis vector in $\mathbb{R}^{n_b}$.

\subsection{State-space Representation}
Defining the state
\begin{equation}
x
=
\begin{bmatrix}
w \\
\dot w
\end{bmatrix},
\end{equation}
the LP model can be written in first-order form as
\begin{equation}
\dot x
=
Ax
+
B_u u
+
B_d d,
\label{eq:lpm_state_space}
\end{equation}

This finite-dimensional model preserves the main physical effects of the continuum system, including beam flexibility, localized support compliance, and disturbance/actuator placement, while remaining suitable for simulation and adaptive control design.

\section{Control}
\label{sec:control}
\begin{figure*}[h]
    \centering
    \begin{tikzpicture}[
        >=latex,
        every node/.style={font=\small},
        block/.style={
            draw,
            rectangle,
            rounded corners=2pt,
            minimum height=0.9cm,
            minimum width=1.5cm,
            align=center,
            inner sep=5pt
        },
        signal/.style={->,thick},
        line/.style={thick}
    ]

    \node[block] (ctrl) at (0,0)
        {Control law\\ \eqref{eq:control_law_dmac}};

    \node[block] (lqr) at (-2.5,0)
        {LQR};

    \node[block] (dma) at (0,-1.5)
        {DMA\\ \eqref{eq:dma_model}};

    \node[block] (im) at (0,-3.0)
        {Internal model\\
        \eqref{eq:internalModelDynamics},
        \eqref{eq:augmented_state}};

    \node[block] (plant) at (3.5,0)
        {Beam dynamics\\ \eqref{eq:lpm_state_space}};

    \draw[signal] (ctrl.east) --
        node[above] {$u_k$} (plant.west);

    \node (dist) at (3.5,1.3) {$d$};
    \draw[signal] (dist) -- (plant.north);

    \draw[signal] (dma.west) -|
        node[pos=0.25,above] {$\Theta_k^\rmS$}
        (lqr.south);

    \draw[signal] (lqr.east) --
        node[above] {$\Theta_k^\rmC$} (ctrl.west);

    \draw[signal] (plant.south) |-
        node[pos=0.75,above] {$\xi_k$} (dma.east);

    \draw[signal] (plant.south) |-
        node[pos=0.75,above] {$y_k$} (im.east);

    \draw[signal] (im.west) -| +(-2.5,0) |-
        node[pos=0.25,left] {$z_k$}
        ([yshift=0.35cm]ctrl.north)
        -- (ctrl.north);

    \draw[signal] ([xshift=-0.5cm]plant.west) |-
        node[pos=0.75,above] {$u_k$}
        (dma.20);

    \end{tikzpicture}
    \caption{DMAC architecture for harmonic vibration suppression.
    The DMA algorithm identifies the local model
    $\Theta_k^\rmS$ from measured data, which is used
    for LQR feedback synthesis.
    The internal model augments the measured state
    with harmonic disturbance dynamics to construct
    the feedback state $z_k$.}
    \label{fig:DMAC_architecture}
\end{figure*}
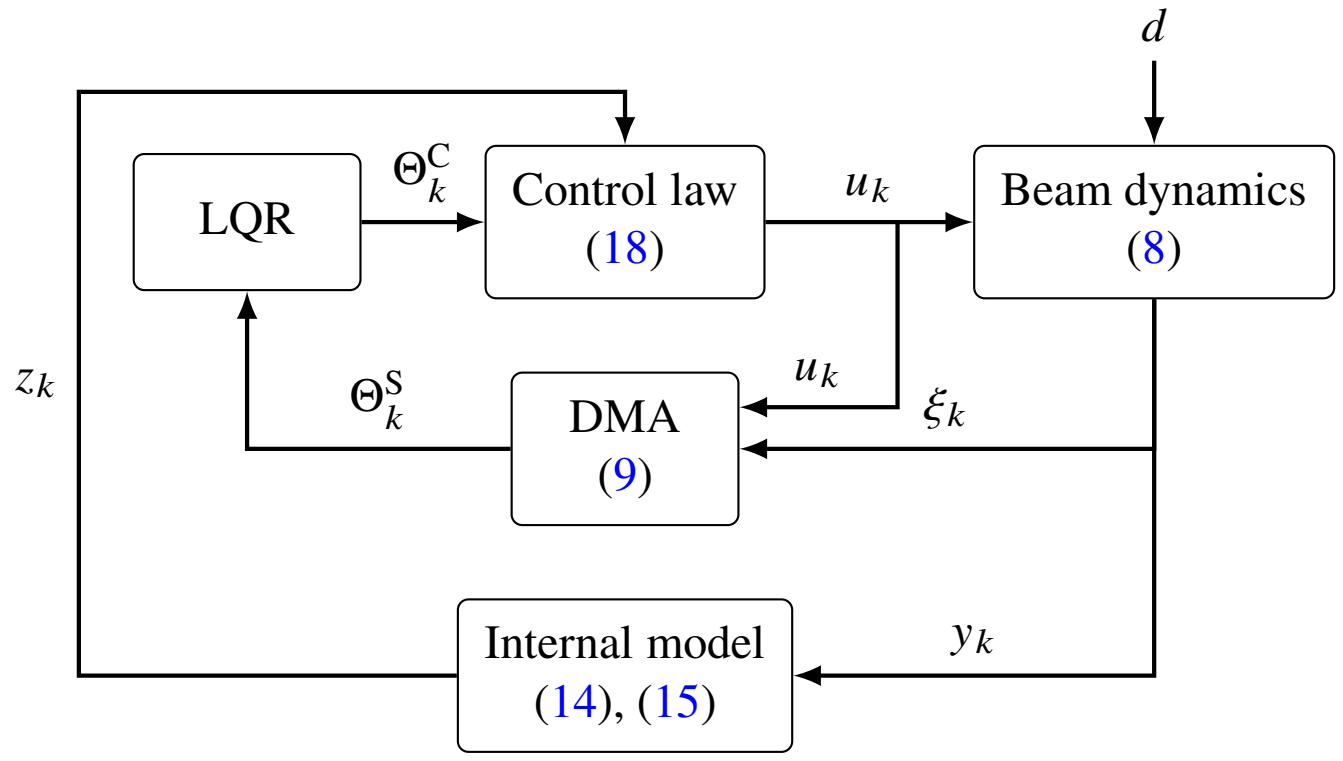

This section summarizes the Dynamic Mode Adaptive Control (DMAC) framework, shown in Figure~\ref{fig:DMAC_architecture}, used for vibration suppression in the soft-supported beam system.

The control objective is to attenuate beam vibrations induced by the disturbance input $d$ by modulating the actuator input $u$ using sparse displacement and velocity measurements.
To achieve this objective, the present work employs the DMAC framework, which combines online data-driven system identification with LQR feedback synthesis.

\subsection{Dynamic Mode Approximation}

At each sampling instant $k$, the DMAC framework recursively identifies a local discrete-time linear representation of the measured dynamics of the form
\begin{align}
    \xi_{k+1}
    =
    \Theta_k^{\rmS}
    \begin{bmatrix}
        \xi_k \\
        u_k
    \end{bmatrix},
    \label{eq:dma_model}
\end{align}
where $\xi_k$ denotes the measured portion of the state and $\Theta_k^{\rmS}$ is the identified local state-space model obtained using the Dynamic Mode Approximation (DMA) algorithm \cite{oveissi2026dmac}.
The identified model is updated online using streaming measurement data, thereby allowing the controller to adapt to variations in support compliance, structural uncertainties, and unmodeled dynamics.

The identified model is subsequently used to synthesize a feedback controller online.
In particular, the controller gain matrix $\Theta_k^{\rmC}$ is computed using a discrete-time linear quadratic regulator (LQR) formulation with internal-model augmentation for vibration suppression.
The resulting controller therefore combines online system identification with LQR feedback synthesis.

\subsection{Controller Parameterization for Harmonic Disturbance Rejection}

This subsection presents the controller parameterization used for rejection of harmonic disturbances with known frequencies.
The identified discrete-time dynamics are augmented with an internal-model representation of the disturbance frequencies so that the controller can synthesize feedback gains that attenuate persistent sinusoidal vibrations.
The formulation is developed using the identified DMA model and therefore operates directly on the measured state vector $\xi_k$ used by the DMAC framework.

\paragraph{Identified System Model.}
Consider the discrete-time system
\begin{align}
    \xi_{k+1}
    &=
    A \xi_k
    +
    B u_k
    +
    D w_k,
    \label{eq:id_model_xik}
    \\
    y_k
    &=
    C \xi_k,
    \label{eq:id_model_yk}
\end{align}
where
$\xi_k \in \BBR^{l_\xi}$,
$u_k \in \BBR^{l_u}$,
$y_k \in \BBR^{l_y}$,
and
$w_k \in \BBR^{l_w}$
is an exogenous harmonic disturbance generated by
\begin{align}
    w_{k+1}
    =
    S w_k,
\end{align}
with
$S \in \BBR^{l_w \times l_w}$
containing the disturbance frequencies of interest.
The matrices $A$ and $B$ represent the state and input matrices identified by DMA, while $D$ describes the disturbance influence for analysis.

For vibration suppression, the reference is chosen as $r_k=0$.
Therefore, the error is given by
\begin{align}
    e_k
    \isdef
    r_k-y_k
    =
    -y_k
    =
    -C\xi_k.
\end{align}

\paragraph{Internal-Model Dynamics.}
To embed the disturbance frequencies within the controller, we use the internal-model state
\begin{align}
    \eta_{k+1}
    =
    S\eta_k
    +
    Ge_k,
    \label{eq:internalModelDynamics}
\end{align}
where
$\eta_k \in \BBR^{l_w}$
and
$G \in \BBR^{l_w \times l_y}$
is chosen such that $(S,G)$ is controllable.

The augmented state is defined as
\begin{align}
    z_k
    \isdef
    \matl
        \xi_k \\
        \eta_k
    \matr.
    \label{eq:augmented_state}
\end{align}
The augmented dynamics are then given by
\begin{align}
    z_{k+1}
    =
    \bar A z_k
    +
    \bar B u_k
    +
    \bar D w_k,
\end{align}
where
\begin{align}
    \bar A
    \isdef
    \matl
        A & 0 \\
        -GC & S
    \matr,
    \quad
    \bar B
    \isdef
    \matl
        B \\
        0
    \matr,
    \quad
    \bar D
    \isdef
    \matl
        D \\
        0
    \matr.
\end{align}

\paragraph{Adaptive Feedback Controller.}
The controller is parameterized as
\begin{align}
    u_k
    =
    \Theta_k^\rmC z_k
    =
    \Theta_k^\rmC
    \matl
        \xi_k \\
        \eta_k
    \matr,
    \label{eq:control_law_dmac}
\end{align}
where $\Theta_k^\rmC$ denotes the feedback gain matrix synthesized online using the identified DMA model.

For rejection of a single harmonic disturbance with frequency $\omega_d$, the internal-model dynamics can be constructed using the discrete-time oscillator
\begin{align}
    S
    =
    \matl
        \cos(\omega_d T_s) & \sin(\omega_d T_s) \\
        -\sin(\omega_d T_s) & \cos(\omega_d T_s)
    \matr,
\end{align}
where $T_s$ denotes the sampling period.
A corresponding choice of the input matrix for a scalar regulated output is
\begin{align}
    G
    =
    \matl
        1 \\
        0
    \matr,
\end{align}
for which $(S,G)$ is controllable provided that $\sin(\omega_d T_s)\ne 0$.
Multiple disturbance frequencies can be incorporated by constructing $S$ as a block-diagonal matrix containing oscillator blocks corresponding to each disturbance frequency, with a corresponding choice of $G$.

\section{Numerical Simulations}
\label{sec:simulations}
This section presents numerical simulations evaluating the vibration suppression performance of DMAC for the soft-supported beam model.
A representative vibration suppression scenario is first considered, followed by Monte Carlo simulations investigating sensitivity to variations in plant parameters.

\subsection{Simulation Setup}
\label{sec:simulation_setup}
The soft-supported beam is modeled using $n_b=20$ elements.
A harmonic disturbance with amplitude $A =1 \ {\rm N}$ and frequency $\omega_d=20\pi\ {\rm rad/s}$ is applied at node $5$.
The control objective is to suppress vibrations at the beam tip, located at node $20$.
Two control inputs, denoted $u_1$ and $u_2$, are applied at nodes $12$ and $16$, respectively.
The measured state vector $\xi$ consists of the displacements and velocities at nodes $8$, $12$, $16$, and $20$.

The beam has a nominal mass $m=0.07\ {\rm kg}$ and Young's modulus $E=69\ {\rm GPa}$.
The beam has symmetrical soft supports with Rayleigh damping coefficients $\alpha=1.5$ and $\beta=1\times10^{-5}$.
The actuator inputs are subject to saturation limits of $\pm2\ {\rm N}$. 

The controller sampling period is $T_s=0.001\ {\rm s}$, while the numerical integration step for the beam dynamics is $10^{-4}\ {\rm s}$.
The RLS forgetting factor is $\lambda=0.999$, and the RLS scaling parameter is $r_0=1\times10^{-5}$.
The LQR weighting matrices are constructed as such
$Q = 10^4 e_4 e_4^\rmT + 10^2 e_8 e_8^\rmT,$
where $e_4$ and $e_8$ are the 4th and the 8th columns of the $8 \times 8$ identity matrix and
$R = 10\, I_2 \in \mathbb{R}^{2 \times 2}$
Note that the matrix $Q$ is chosen to penalize the displacement and velocity at the regulated beam tip.

%

The controller is activated after the disturbance-induced oscillations have developed.
The beam and controller parameters specified above are used for the representative simulation and serve as the nominal values for the Monte Carlo simulations.

\subsection{Performance Metric}
\label{sec:performance_metric}
To quantify the magnitude of an oscillating signal $v_k$, we compute its \textit{exponentially weighted moving RMS}
\begin{align}
    v_{{\rm rms},k}
        &=
        \sqrt{
            (1-\gamma)
            \sum_{i=1}^{k-1}
            \gamma^{k-1-i}\|v_i\|_2^2
        }
        =
        \sqrt{
            \gamma v_{{\rm rms},k-1}^2
            +
            (1-\gamma)\|v_{k-1}\|_2^2
        },
    \label{eq:moving_rms}
\end{align}
where $\gamma\in(0,1)$ is the exponential forgetting factor and $v_{{\rm rms},0}=0$.
The forgetting factor $\gamma$ determines how quickly older samples are discounted, with larger values producing smoother RMS estimates but slower responses to changes in the signal magnitude.
To specify the effective averaging horizon, we parameterize $\gamma$ using $n_{\rm samp}>0$ as
\begin{align}
    \gamma
    =
    \frac{n_{\rm samp}}{n_{\rm samp}+1}.
    \label{eq:gamma_nsamp}
\end{align}
In this work, we set $n_{\rm samp}=100$, which yields $\gamma=100/101\approx0.99$.

The \textit{steady-state RMS level} of $v_k$ is defined as the average of the final $N$ moving RMS values,
\begin{align}
    v_{\rm ss}
        \isdef
        \frac{1}{N}
        \sum_{i=1}^{N}
        v_{{\rm rms},k_f-i+1},
    \label{eq:steady_state_rms}
\end{align}
where $k_f$ denotes the final simulation sample.
In this work, we set $N=100$.

Applying \eqref{eq:steady_state_rms} to the regulated output $y_k$ and each control input $u_{1,k}$ and $u_{2,k}$ yields the steady-state vibration level $y_{\rm ss}$ and control efforts $u_{1,\rm ss}$ and $u_{2,\rm ss}$, respectively.
The percentage reduction in steady-state vibration is defined as
\begin{align}
    J_{\rm sup}
        \isdef
        100\left(
            1-\frac{y_{\rm ss,CL}}{y_{\rm ss,OL}}
        \right),
    \label{eq:J_sup}
\end{align}
where $y_{\rm ss,OL}$ and $y_{\rm ss,CL}$ denote the steady-state vibration levels for the open-loop and closed-loop simulations, respectively.
The corresponding vibration suppression in decibels is defined as
\begin{align}
    y_{\rm sup}
        \isdef
        20\log_{10}
        \left(
            \frac{y_{\rm ss,OL}}{y_{\rm ss,CL}}
        \right).
    \label{eq:vibration_suppression}
\end{align}

\subsection{Vibration Suppression}
\label{sec:vibration_suppression}
\begin{figure}[h!]
    \centering
    \includegraphics[width=1\columnwidth]{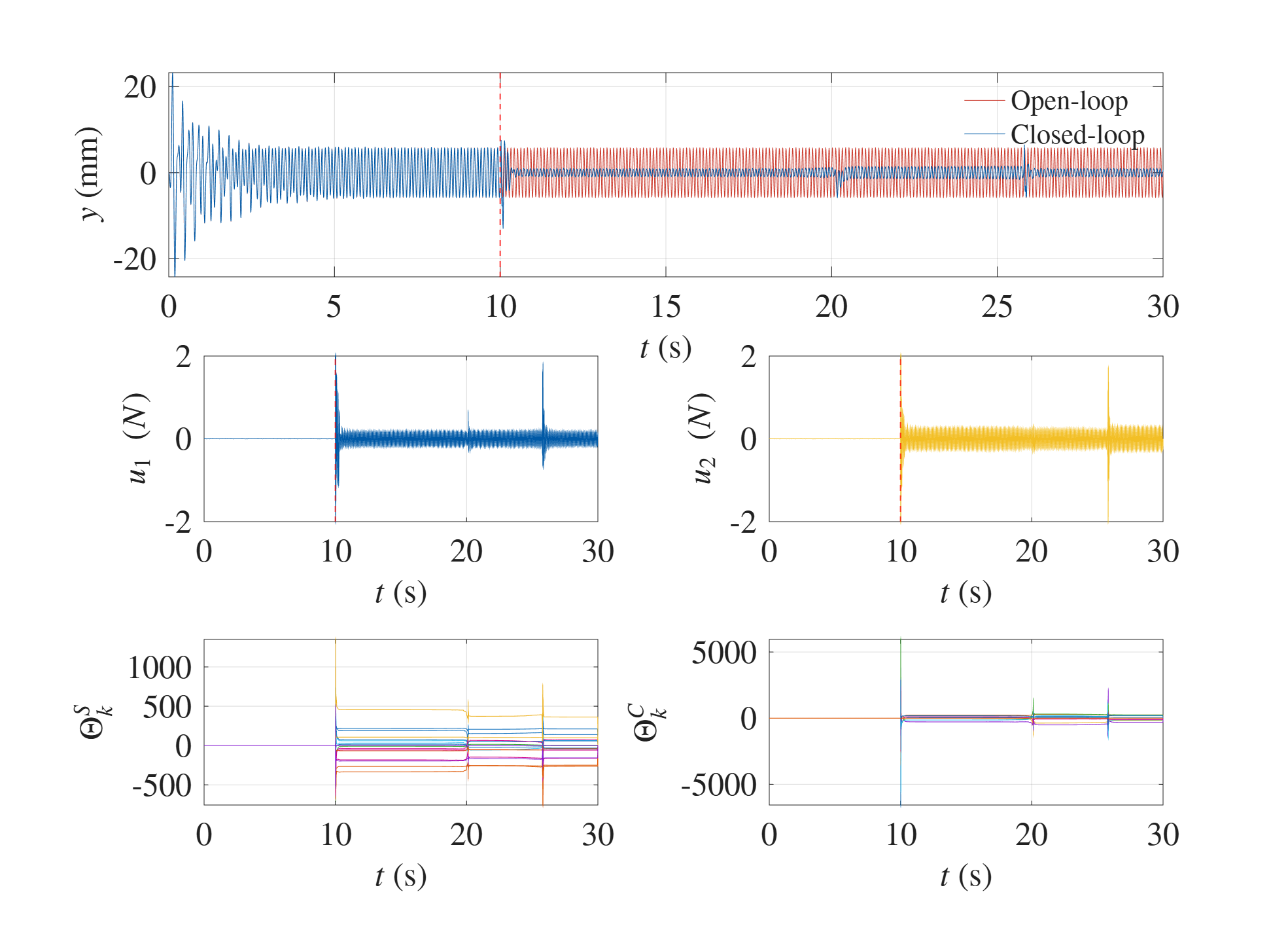}
    \caption{Vibration suppression using DMAC for a harmonic disturbance applied at node $5$ with frequency $\omega_d=20\pi\ {\rm rad/s}$.
    The controller regulates tip vibrations at node $20$ using actuators at nodes $12$ and $16$.}
    \label{fig:Free_Free_10Hz_v3}
\end{figure}

Figure~\ref{fig:Free_Free_10Hz_v3} shows the vibration suppression results for the configuration described in Section~\ref{sec:simulation_setup}.
The vertical dashed red line indicates the time at which DMAC is activated.
Figure~\ref{fig:Free_Free_10Hz_v3}(a) shows the beam-tip displacement.
Substantial attenuation of the disturbance-induced oscillations is observed following controller activation.

Figures~\ref{fig:Free_Free_10Hz_v3}(b)--(c) show the control inputs $u_1$ and $u_2$, respectively.
The horizontal dashed black lines denote the actuator saturation limits.
Figures~\ref{fig:Free_Free_10Hz_v3}(d)--(e) show the evolution of the identified local state-space model $\Theta_k^\rmS$ and feedback gain matrix $\Theta_k^\rmC$, respectively.
These results illustrate the online adaptation of the identified dynamics and feedback controller during vibration suppression.

\subsection{Disturbance Frequency Variation}
\label{sec:frequency_variation}
\begin{figure}[h!]
    \centering
    \includegraphics[width=\columnwidth]{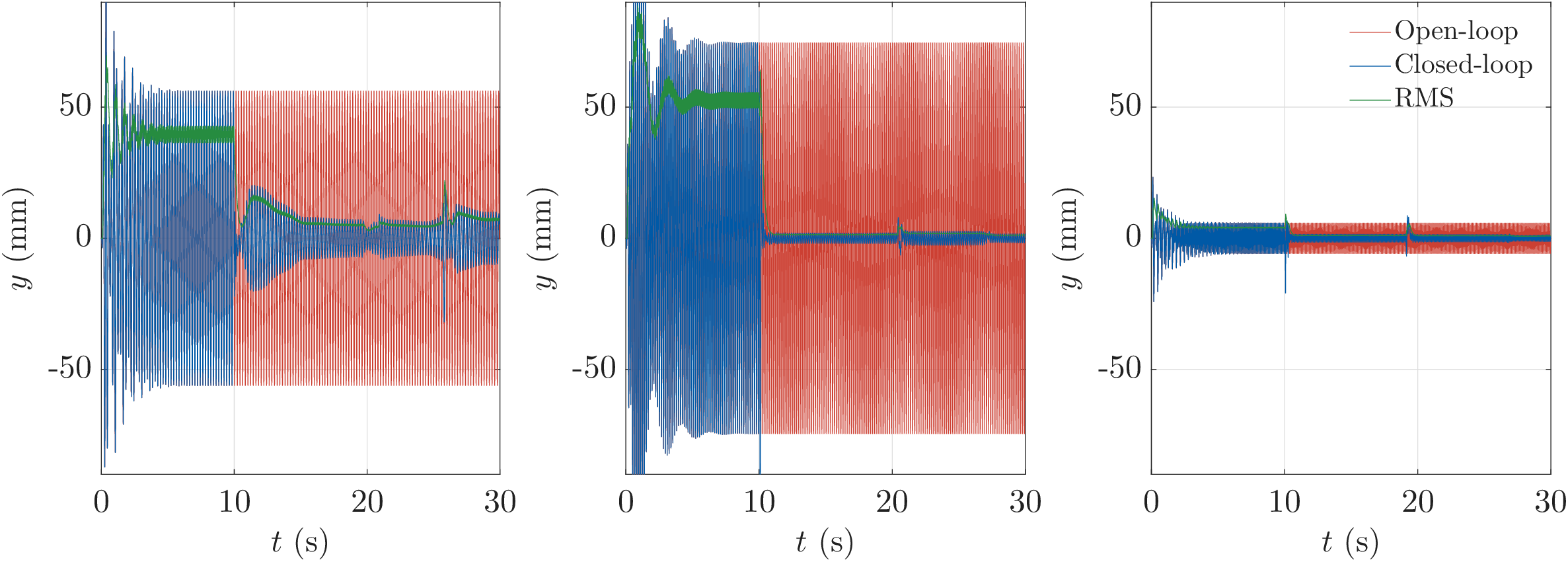}
    \caption{Vibration suppression using DMAC for harmonic disturbances with frequencies $f_d=5$, $7$, and $10\ {\rm Hz}$, shown from left to right.
    The internal-model frequency is fixed at $10\ {\rm Hz}$, and the controller is activated at $t=10\ {\rm s}$ in each simulation.}
    \label{fig:FreeFree_Frequency_Sweep}
\end{figure}

To investigate the sensitivity of vibration suppression to the disturbance frequency, additional simulations are conducted for harmonic disturbances with frequencies $f_d=5$, $7$, and $10\ {\rm Hz}$.
The internal-model frequency is fixed at $10\ {\rm Hz}$ in all three simulations, while the remaining controller parameters are unchanged.
Figure~\ref{fig:FreeFree_Frequency_Sweep} shows the corresponding beam-tip displacements and exponentially weighted moving RMS levels.
The results demonstrate vibration attenuation at all three disturbance frequencies, including cases in which the disturbance frequency differs from the frequency used in the internal model.
The open-loop vibration amplitudes and closed-loop transient responses differ across the three cases, indicating that suppression performance depends on the disturbance frequency.
These results suggest that DMAC can provide vibration attenuation even when the internal-model frequency does not match the actual disturbance frequency.

\subsection{Monte Carlo Simulations}
\label{sec:monte_carlo}
Monte Carlo simulations are conducted to investigate the sensitivity of vibration suppression performance to variations in the physical parameters of the beam.
The simulation configuration described in Section~\ref{sec:simulation_setup} is retained, with selected plant parameters varied around their nominal values.
A total of $100$ Monte Carlo trials are performed.

The varied parameters are the beam mass $m$, Young's modulus $E$, and the Rayleigh damping coefficients $\alpha$ and $\beta$.
Each parameter is sampled independently from a uniform distribution spanning $\pm20\%$ of its nominal value.
These parameters are varied simultaneously in each trial, while the DMAC controller parameters are held fixed.

For each trial, the steady-state vibration levels and control efforts are computed using \eqref{eq:steady_state_rms}.
The percentage reduction in vibration is computed using \eqref{eq:J_sup} by comparing the corresponding open-loop and closed-loop responses.

\begin{figure}[h!]
    \centering
    \includegraphics[width=\columnwidth]{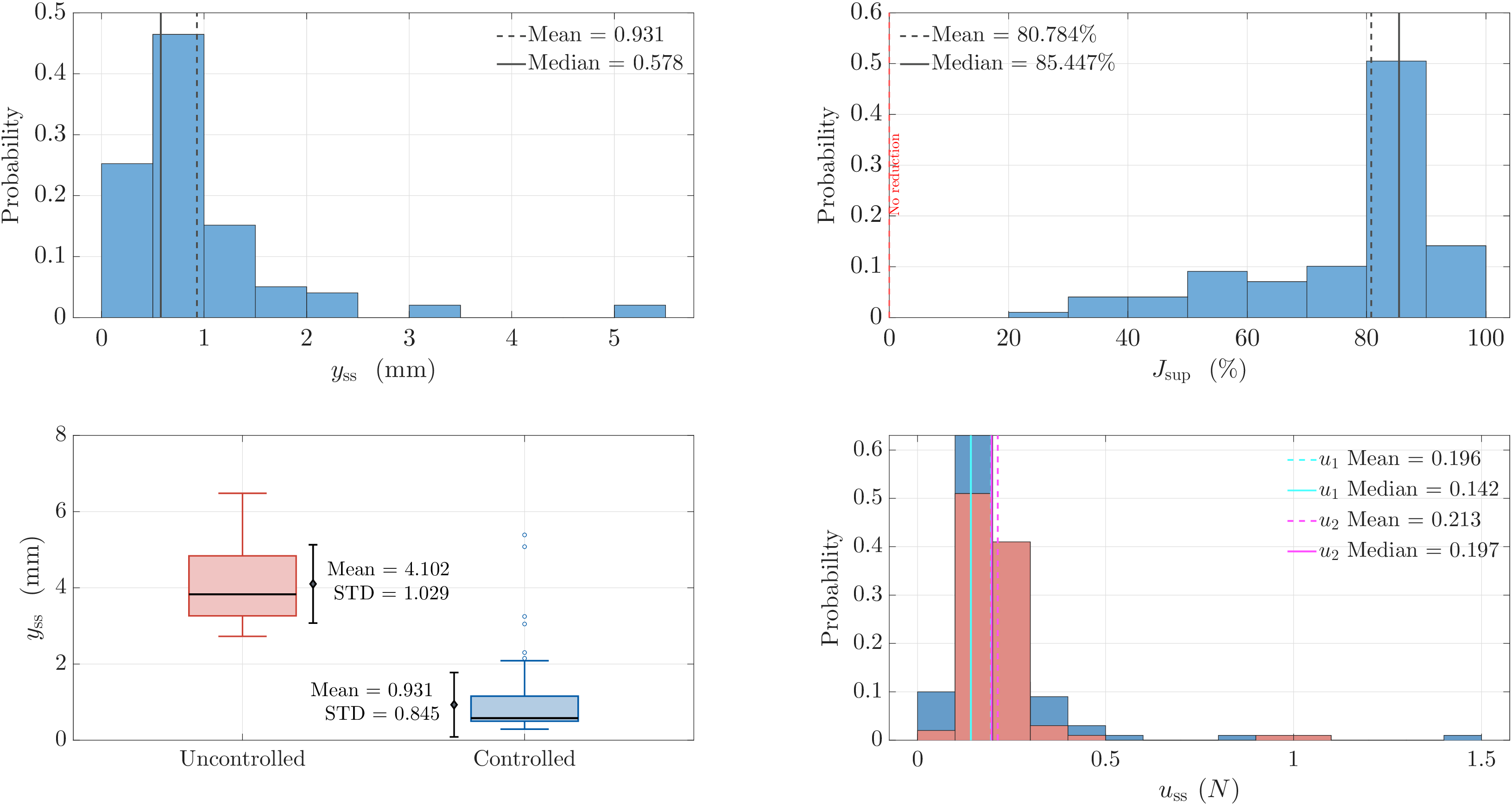}
    \caption{Monte Carlo simulation results for $100$ trials with variations in beam mass, Young's modulus, and Rayleigh damping coefficients.}
    \label{fig:MonteCarloResults}
\end{figure}

Figure~\ref{fig:MonteCarloResults} presents the Monte Carlo simulation results.
Across the $100$ trials, the mean and median reductions in RMS vibration are $80.784\%$ and $85.447\%$, respectively.
The mean steady-state RMS displacement decreases from $4.102\ {\rm mm}$ in the open-loop simulations to $0.931\ {\rm mm}$ with DMAC.
Vibration attenuation is achieved in nearly all trials, although a small number of parameter combinations exhibit reduced performance and increased control effort.
These results indicate that DMAC maintains effective vibration suppression across the parameter variations considered, while also revealing sensitivity to certain combinations of structural parameters.

\begin{figure}[h!]
    \centering
    \includegraphics[width=\columnwidth]{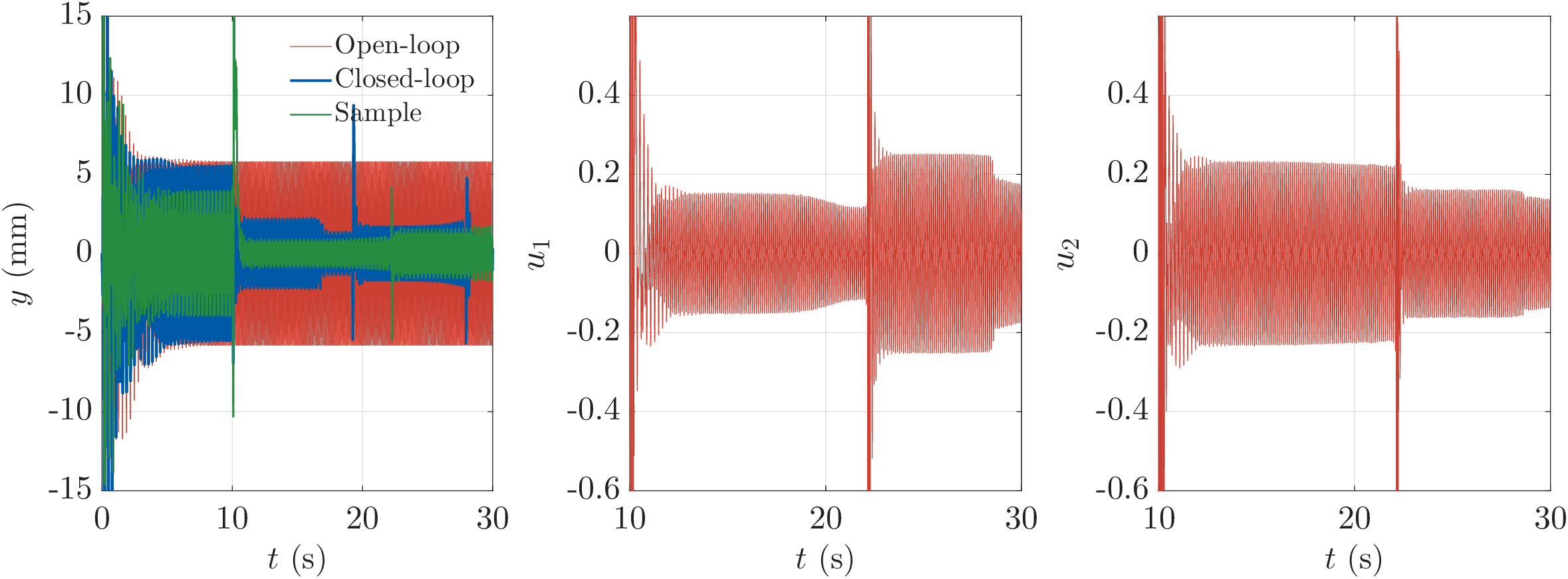}
    \caption{Representative Monte Carlo simulation showing beam-tip displacement and control inputs under variations in beam mass, Young's modulus, and Rayleigh damping coefficients.}
    \label{fig:MonteCarloSample}
\end{figure}

Figure~\ref{fig:MonteCarloSample} shows a representative Monte Carlo trial, illustrating the vibration attenuation and corresponding control inputs.

\section{Limitations and Future Work}
\label{sec:limitations}
The results presented in this paper demonstrate the application of DMAC to vibration suppression in a simplified soft-supported beam model.
However, several limitations remain.

First, the soft-supported beam is a surrogate for helicopter airframe dynamics rather than a validated representation of a specific rotorcraft structure.
Although the model captures bending flexibility and localized support compliance, it does not account for the three-dimensional structural dynamics and distributed structural coupling of an actual helicopter airframe.
Establishing the extent to which the results carry over to more representative structural models remains an open task.

Second, the numerical simulations consider harmonic disturbances at several frequencies while maintaining a fixed internal-model frequency.
Although the results demonstrate vibration attenuation even when the disturbance frequency differs from the internal-model frequency, they do not establish guaranteed rejection of disturbances with arbitrary unknown or time-varying frequencies.
Extending the approach to multiple simultaneous harmonics and developing methods for estimating or adapting the internal-model frequencies remain open research directions.

Third, the Monte Carlo simulations investigate variations in beam mass, Young's modulus, and Rayleigh damping coefficients.
Although these simulations demonstrate vibration attenuation across the parameter variations considered, they do not establish performance guarantees under arbitrary modeling errors or variations in support compliance.
The sensitivity of the controller to support stiffness, support damping, actuator placement, and measurement availability requires further investigation.

Finally, the results are limited to numerical simulations.
Experimental validation on a soft-supported beam testbed is needed to investigate the effects of sensor noise, actuator dynamics, unmodeled structural modes, and implementation constraints.
Such experiments would also help establish the practical operating conditions under which DMAC provides reliable vibration suppression.

\section{Conclusions}
\label{sec:conclusions}
This paper presented a soft-supported beam surrogate model for investigating vibration suppression in compliant helicopter airframe structures.
A continuum Euler--Bernoulli beam formulation with localized compliant supports was developed together with a control-oriented lumped-parameter approximation.
The resulting model captures the effects of support compliance on the flexible vibration characteristics of the structure.

Dynamic Mode Adaptive Control (DMAC) was employed to suppress disturbance-induced vibrations using online local system identification and LQR feedback synthesis without requiring an accurate structural model.
The controller incorporates harmonic internal-model augmentation for rejection of persistent sinusoidal disturbances.
Numerical simulations demonstrated substantial vibration attenuation using two actuators and sparse displacement and velocity measurements.
Additional simulations demonstrated vibration attenuation at disturbance frequencies of $5$, $7$, and $10\ {\rm Hz}$ while maintaining a fixed internal-model frequency of $10\ {\rm Hz}$.
Monte Carlo simulations further investigated sensitivity to variations in structural parameters and damping coefficients, achieving a mean reduction in RMS vibration of $80.784\%$ across $100$ trials.
These results demonstrate the potential of DMAC for adaptive vibration suppression in flexible structures with uncertain dynamics.

\bibliography{bib_paper}
\end{document}